\documentclass[aps, prapplied, reprint, amsmath, amssymb, superscriptaddress,floatfix
]{revtex4-2}

\usepackage{graphicx}
\usepackage{dcolumn}
\usepackage{bm}
\usepackage{xcolor}

\begin{document}

\title{Whispering-gallery-like magnons enhance optomagnonic coupling in YIG microdisk resonators
}

\author{D.M. Krichevsky}
\email{krichevskii.dm@phystech.edu}
\affiliation{Russian Quantum Center, 30 Bolshoy Boulevard, building 1, Skolkovo Innovation Center territory, Moscow, 121205, Russia}

\author{S.S. Demirchyan}
\email{sevakdemirchyan@gmail.com}
\affiliation{Russian Quantum Center, 30 Bolshoy Boulevard, building 1, Skolkovo Innovation Center territory, Moscow, 121205, Russia}

\author{D.V. Konkov}
\affiliation{Russian Quantum Center, 30 Bolshoy Boulevard, building 1, Skolkovo Innovation Center territory, Moscow, 121205, Russia}
\affiliation{Faculty of Physics, Lomonosov Moscow State University, Leninskie Gory, Moscow 119991, Russia}

\author{V.I. Belotelov}
\affiliation{Russian Quantum Center, 30 Bolshoy Boulevard, building 1, Skolkovo Innovation Center territory, Moscow, 121205, Russia}
\affiliation{Faculty of Physics, Lomonosov Moscow State University, Leninskie Gory, Moscow 119991, Russia}

\date{\today}

\begin{abstract}
The conversion between microwave and optical photons is essential for quantum information transfer. Magnetic dielectric resonators provide a promising platform for such conversion. Recently, disk-shaped resonators have been shown to exhibit stronger optomagnonic coupling between TE and TM optical modes mediated by the Kittel magnon mode than their spherical counterparts. Here, we show that employing whispering-gallery-like magnon modes in yttrium iron garnet (YIG) microdisks offers two key advantages: enhanced optomagnonic coupling and greater flexibility in satisfying the triple-resonance condition. Unlike the uniform Kittel mode, whispering-gallery-like magnons enable coupling between TE and TM optical whispering-gallery modes with nonadjacent azimuthal indices, allowing optical mode pairs to be selected such that their frequency separation matches the magnon frequency. For disks with a thickness of $1~\mu\mathrm{m}$ and radii ranging from $20$ to $50~\mu\mathrm{m}$, we calculate the vacuum coupling rate $G$ and find a 2.6–3.4-fold enhancement relative to that of the Kittel mode in the corresponding disk. This enhancement is primarily attributed to the reduced effective magnon mode volume arising from the spatial localization of whispering-gallery-like magnons. The maximum coupling rate reaches $|G|/2\pi = 2.2~\mathrm{kHz}$ for a disk radius of $20\,\mu\mathrm{m}$, compared with $0.84~\mathrm{kHz}$ for the Kittel mode. Our results demonstrate that whispering-gallery-like magnon modes provide a route toward simultaneously enhancing optomagnonic coupling and achieving triple resonance in magnetic dielectric microresonators.
\end{abstract}
\maketitle
\section{\label{sec.1}Introduction}
Quantum computing and quantum communication hold considerable promise for a broad range of scientific and technological applications \cite{acin2018quantum}. Superconducting circuits are among the leading platforms for quantum information processing, with qubits typically operating at microwave frequencies in the gigahertz range \cite{arute2019quantum}. This frequency range poses challenges for long-distance quantum networking.

At room temperature, microwave-frequency modes exhibit a large thermal population, while long-distance microwave transmission typically incurs substantially higher losses than transmission through optical fibers. In contrast, optical-frequency modes have negligible thermal occupation at room temperature, and optical photons can be transmitted over long distances through low-loss telecommunication fibers. This motivates the development of quantum transducers capable of coherently converting quantum states between the microwave and optical domains \cite{lauk2020perspectives}.

A variety of approaches to microwave-to-optical quantum transduction have been proposed and experimentally investigated, including those based on nonlinear electro-optic interactions \cite{rueda2016efficient}, Rydberg atomic ensembles \cite{han2018coherent}, optomechanical systems \cite{andrews2014bidirectional}, and piezo-optomechanical devices \cite{jiang2020efficient}. The demonstration of coherent coupling between a superconducting qubit and the Kittel magnon mode in yttrium iron garnet (YIG) \cite{tabuchi2015coherent} stimulated interest in using magnons as intermediate excitations for microwave-to-optical conversion. The interaction between magnons and optical photons is mediated by magneto-optical effects, commonly described in terms of the Faraday and inverse Faraday effects \cite{pershan1966theoretical}. A key advantage of magnon-mediated transduction is the ability to tune the magnon frequency with an external magnetic field. However, the weak single-photon magneto-optical coupling remains a major limitation. The first experimental demonstration of bidirectional microwave-to-optical conversion mediated by ferromagnetic magnons employed the uniform Kittel mode in YIG \cite{hisatomi2016bidirectional}.

YIG is particularly attractive for this purpose because it combines exceptionally low magnetic damping with a high spin density and optical transparency in the near-infrared range. Nevertheless, the conversion efficiency achieved in these demonstrations was extremely low. A natural approach to enhancing the interaction is to use the magnetic medium itself as an optical resonator, thereby confining the optical field within the magnetic material and enhancing its interaction with magnons. This approach was realized in YIG spheres supporting optical whispering-gallery modes \cite{osada2016cavity,zhang2016optomagnonic,haigh2016triple}. Although cavity enhancement enabled the observation of pronounced magnon-induced Brillouin scattering and the associated angular-momentum selection rules, the single-photon optomagnonic coupling remained weak. A subsequent implementation based on an integrated YIG waveguide cavity achieved the single-photon coupling rate of approximately $G/2\pi=17~\mathrm{Hz}$  \cite{zhu2020waveguide}, while an open magneto-optical cavity incorporating a thin YIG film yielded an estimated coupling rate of approximately $50~\mathrm{Hz}$  \cite{haigh2020subpicoliter}.

A transition to planar resonator geometries, such as microdisks and microrings, has recently been proposed \cite{demirchyan2026magnon}. Theoretical calculations predicted a significant enhancement of the single-photon optomagnonic coupling rate, reaching up to $4.5~\mathrm{kHz}$ for YIG microdisks and microrings with radii as small as $5~\mu\mathrm{m}$ on gadolinium gallium garnet (GGG) substrates. This enhancement was attributed to the reduced optical and magnon mode volumes. However, optical-mode leakage can significantly reduce the overall conversion efficiency, particularly in resonators with radii below approximately $30$–$40\,\mu\mathrm{m}$. Moreover, geometric birefringence can lead to frequency mismatches of up to several hundred gigahertz between TE and TM optical modes, making it difficult to satisfy the triple-resonance condition and thereby limiting the conversion efficiency.

Recent advances in fabrication techniques have enabled the realization of high-quality pedestal supported YIG microdisk resonators~\cite{yambe2026high}, making them promising candidates for optomagnonic devices. The use of nonuniform magnon modes to enhance optomagnonic coupling has also been investigated theoretically. In Ref.~\onlinecite{sharma2019optimal}, a significant enhancement of the coupling to surface magnons relative to the Kittel mode was predicted for YIG spheres. In Ref.~\onlinecite{wu2021optimal}, higher-order magnon modes in YIG microdisks were theoretically shown to provide substantially stronger coupling than the Kittel mode.  They also showed that reducing the disk dimensions can further enhance the coupling strength. However, their analysis focused on relatively large disks and high-order magnons with azimuthal indices of the order of $10^3$. In substantially smaller disks, such modes become increasingly difficult to excite due to exchange effects, while the demagnetizing field must also be taken into account to accurately describe the magnon modes. Furthermore, whispering-gallery-like magnon modes have been experimentally observed in small ferromagnetic disks~\cite{schultheiss2019excitation}. Nevertheless, enhancing the coupling strength alone does not ensure triple resonance, which also requires matching the optical mode frequency separation to the magnon frequency.

In this study, we theoretically demonstrate an enhancement of the optomagnonic coupling rate by a factor of up to 3.4 in YIG microdisk resonators by employing both optical whispering-gallery modes and whispering-gallery-like magnon modes. Using micromagnetic simulations that account for both exchange interactions and demagnetizing fields, we consider spatially localized WGM-like magnon modes with relatively low azimuthal indices ($m_\nu=3-8$). Unlike the uniform Kittel mode, these magnon modes enable coupling between TE and TM optical modes with nonadjacent azimuthal indices, allowing optical mode pairs with gigahertz-scale frequency separations to be selected and matched to the magnon frequencies by tuning the external magnetic field. Based on a systematic analysis of the spatial overlap between optical and magnon modes, selection rules, and mode spectra, we predict unit cooperativity and maximal conversion efficiency at an incident optical pump power as low as approximately $10~\mathrm{mW}$.

\section{\label{sec.2}Theoretical Model}

\subsection{\label{sec.2.1} Optomagnonic Interaction Hamiltonian}
To describe the interaction between light and a magnetic medium, we consider a Hamiltonian that includes the electronic subsystem, the electromagnetic field, and their mutual coupling. The spin subsystem can be described by the Heisenberg Hamiltonian, which accounts for exchange interactions between spins and their Zeeman coupling to an external magnetic field \cite{kittel}. For realistic samples with finite dimensions and specific geometries, additional contributions, such as magnetic dipole–dipole interactions and magnetic anisotropy, must also be included in the Hamiltonian \cite{gurevich2020magnetization}. Using the Holstein–Primakoff transformation \cite{holstein1940field}, the ferromagnetic Hamiltonian can be expressed in terms of bosonic operators $\hat{b}_{\nu}^{\dagger}$ and $\hat{b}_{\nu}$. By retaining only the leading-order terms in the expansion, neglecting magnon–magnon interactions, and diagonalizing the resulting quadratic Hamiltonian, the spin system can be described as a set of independent harmonic oscillators. Similarly, the electromagnetic field can be quantized, and its Hamiltonian expressed as a sum of harmonic oscillators \cite{scully1997quantum}.

At optical frequencies, the direct Zeeman coupling between the magnetic field of light and the spin magnetic moments is much weaker than the electric-dipole-mediated magneto-optical interaction \cite{fleury1968scattering}. Moreover, the large frequency mismatch between optical photons, with frequencies $\omega_o/2\pi$ of hundreds of terahertz, and magnons, with frequencies $\omega_m/2\pi$ in the gigahertz range, prevents resonant direct photon–magnon conversion. In contrast, the electric field of light couples to the spin subsystem indirectly through spin–orbit interactions \cite{borovik1982brillouin}. This interaction can be described through the magnetization dependence of the electric displacement field or, equivalently, of the dielectric permittivity tensor \cite{le1971theory}.

The dependence of the dielectric permittivity tensor on the magnetization $\vec{M}$ gives rise to various magneto-optical effects. In this work, we assume that the magneto-optical correction is small and retain only terms linear in the magnetization. For yttrium iron garnet (YIG), which has a cubic crystal structure, the dielectric permittivity tensor to first order in magnetization takes the form \cite{zvezdin1997modern}:
\begin{equation}
    \label{eq.1}
    \varepsilon_{ij}(\vec{M})=\varepsilon_0\left(\varepsilon_r\delta_{ij}-if\sum_{k}\varepsilon_{ijk}M_k\right),
\end{equation}
where $\varepsilon_0$ is the vacuum permittivity, $\varepsilon_r$ is the relative dielectric permittivity in the absence of magneto-optical corrections, $\delta_{ij}$ is the Kronecker delta, $f$ is the magneto-optical constant, $\varepsilon_{ijk}$  is the Levi-Civita symbol, and $M_k$ is the $k$-th component of the magnetization vector $\vec{M}$.

A detailed derivation of the photon-magnon interaction Hamiltonian, including the quantized expressions for the optical and magnon fields, is provided in Appendix~\ref{App.A}. The resulting Brillouin light-scattering Hamiltonian takes the form:
\begin{equation}
    \label{eq.2}
    \hat{H}_{BLS}=-i\varepsilon_0f\int \delta\hat{\vec{M}}(\vec{r},t)\cdot\left[\hat{\vec{E}}^{(-)}(\vec{r},t)\times\hat{\vec{E}}^{(+)}(\vec{r},t)\right]dV,
\end{equation}
where $\delta\hat{\vec{M}}(\vec{r},t)$ denotes the dynamic magnetization operator, while $\hat{\vec{E}}^{(+)}(\vec{r},t)$ and $\hat{\vec{E}}^{(-)}(\vec{r},t)$ represent the positive- and negative-frequency components of the quantized electric field, respectively. Substituting the quantized field expressions into Eq.~\eqref{eq.2}, we identify a term  $\hat{a}_f^{\dagger}\hat{a}_i\hat{b}_{\nu}$ with the phase factor $e^{i(\omega_f-\omega_i-\omega_{\nu})t}$, corresponding to the resonance condition $\omega_f=\omega_i+\omega_{\nu}$ (anti-Stokes process). Similarly, the term $\hat{a}_f^{\dagger}\hat{a}_i\hat{b}_{\nu}^{\dagger}$ carries the phase factor $e^{i(\omega_f-\omega_i+\omega_{\nu})t}$ and satisfies  the resonance condition  $\omega_f=\omega_i-\omega_{\nu}$ (Stokes process). Within the rotating-wave approximation, retaining only the slowly varying terms in Eq.~\eqref{eq.2}, the interaction Hamiltonian becomes:
\begin{equation}
    \label{eq.3}
\hat{H}_{int}=\hbar\sum_{fi,\nu}\left[G_{fi,\nu}^{(+)}\hat{a}_f^{\dagger}\hat{a}_i\hat{b}_{\nu}+G_{fi,\nu}^{(-)}\hat{a}_f^{\dagger}\hat{a}_i\hat{b}_{\nu}^{\dagger}\right],
\end{equation}
where the coupling coefficients are given by:
\begin{subequations}
\label{eq.4}
\begin{align}
G_{fi,\nu}^{(+)}&=-\frac{ifM_s}{2\varepsilon_r}\sqrt{\frac{\omega_f\omega_i}{V_{o,f}V_{o,i}}}\int[\vec{u}_f^*(\vec{r})\times\vec{u}_i(\vec{r})]\cdot\delta\vec{m}_{\nu}(\vec{r})\,dV,\label{eq.4.1}\\
G_{fi,\nu}^{(-)}&=-\frac{ifM_s}{2\varepsilon_r}\sqrt{\frac{\omega_f\omega_i}{V_{o,f}V_{o,i}}}\int[\vec{u}_f^*(\vec{r})\times\vec{u}_i(\vec{r})]
\cdot\delta\vec{m}_{\nu}^{*}(\vec{r})\,dV.
\label{eq.4.2}
\end{align}
\end{subequations}
Here, the indices $i$ and $f$ denote the initial and final optical modes, respectively, while $\nu$ labels the magnon mode. The quantities $\omega_{i,f}$, $V_{o,i(f)}$, and $\vec{u}_{i(f)}(\vec{r})$ represent the angular frequencies, effective mode volumes, and spatial profiles of the corresponding optical modes. The saturation magnetization is denoted by $M_s$, and $\delta\vec{m}_{\nu}(\vec{r})$ is the dimensionless dynamic magnetization profile normalized to a single magnon excitation. The operators $\hat{a}_{i,f}$ ($\hat{a}_{i,f}^{\dagger}$) and $\hat{b}_{\nu}$ ($\hat{b}_{\nu}^{\dagger}$) annihilate (create) photons and magnons in the corresponding modes, respectively. The coupling coefficients $G_{fi,\nu}^{(+)}$ and $G_{fi,\nu}^{(-)}$ describe the anti-Stokes and Stokes scattering processes, respectively.

\subsection{\label{sec.2.2}Optical Whispering-Gallery Modes and WGM-like Magnon Modes}
A detailed treatment of optical whispering-gallery modes (WGMs), including analytical approximations, can be found in Ref.~\cite{demirchyan2026magnon} and its Supplementary Material. We briefly summarize the main methodology in Appendix ~\ref{App.B}. To calculate the optomagnonic coupling constants, spatial profiles, and normalization of the magnon modes must also be determined. The calculation and normalization of WGM-like magnon modes are described in Appendix~\ref{App.C}. Throughout this work, a tilde over an optical or magnon mode profile indicates that the corresponding spatial profile is unnormalized. Here, we present the resulting mode profile normalized to a single magnon excitation: 
\begin{equation}
\label{eq.5}
\delta\vec {m}_{\nu}(\rho,\phi,z)=\sqrt{\frac{g\mu_B}{M_sV_{m,\nu}}}\Theta_{\nu}(\rho,z)e^{-im_{\nu}\phi}\vec {e}_+.
\end{equation}
Here, $\Theta_{\nu}(\rho,z)$ describes the spatial profile of the magnon mode, $m_{\nu}$ is its azimuthal index, and $V_{m,\nu}$ is the effective magnon mode volume. The vector $\vec{e}_{+}$ denotes a circular polarization basis vector, while $g$ and $\mu_{B}$ are the Landé g-factor and Bohr magneton, respectively. In particular, for the spatially uniform Kittel mode, denoted by $\nu=\mathrm{K}$, we have $m_{\mathrm K}=0,\quad\Theta_{\mathrm K}=1$, and $V_{m,\mathrm K}=V_{\mathrm{mag}}$, and therefore $\delta\vec m_{\mathrm K}=\sqrt{\frac{g\mu_B}{M_sV_{\mathrm{mag}}}}\vec e_+$. This result is consistent with the single-magnon normalization of the Kittel mode used in Ref.~\cite{demirchyan2026magnon}.
\subsection{\label{sec.2.3}Selection Rules}
After determining the optical and magnon eigenmodes, we next determine which combinations of these modes can participate in inelastic light scattering. This requires the simultaneous satisfaction of two independent conditions: energy conservation, requiring $\omega_f=\omega_i+\omega_\nu$ for the anti-Stokes process and $\omega_f=\omega_i-\omega_\nu$ for the Stokes process, and conservation of the total angular momentum, which follows from the axial symmetry of the system  and is discussed below.

In the axisymmetric system considered here,the optical eigenmodes can be chosen as eigenstates of the total angular momentum operator about the $z$-axis. The corresponding operator is given by:
\begin{equation}
\label{eq.6}
\hat J_z=\hat L_z+\hat S_z,
\end{equation}
where $\hat L_z$ and $\hat S_z$ are the orbital and spin angular momentum operators, respectively:
\begin{equation}
\label{eq.7}
\hat L_z=-i\hbar\frac{\partial}{\partial\phi},\qquad\hat S_z\vec u=i\hbar\,\vec e_z\times\vec u.
\end{equation}
As shown in Appendix~\ref{App.B}, the optical eigenmodes have the form given by Eq.~\eqref{eq.B3}.  Taking into account the dependence of the cylindrical basis vectors on the azimuthal coordinate, the action of the orbital angular momentum operator yields:
\begin{equation}
\label{eq.8}
\hat L_z\vec u_\alpha=-m_\alpha\hbar\vec u_\alpha-i\hbar e^{-im_\alpha\phi}\left(u_{\rho,\alpha}\vec e_\phi-u_{\phi,\alpha}\vec e_\rho\right).
\end{equation}
For the spin angular momentum operator, we obtain:
\begin{equation}
\label{eq.9}
\hat S_z\vec u_\alpha=i\hbar e^{-im_\alpha\phi}\left(u_{\rho,\alpha}\vec e_\phi-u_{\phi,\alpha}\vec e_\rho\right).
\end{equation}
Combining Eqs.~\eqref{eq.8} and ~\eqref{eq.9}, we obtain:
\begin{equation}
\label{eq.10}
\hat J_z\vec u_\alpha=-m_\alpha\hbar\vec u_\alpha.
\end{equation}
Therefore, the $z$-component of the total angular momentum associated with optical mode $\alpha$ is determined by its azimuthal index $m_\alpha$:
\begin{equation}
\label{eq.11}
\boxed{J_{z,\alpha}^{\mathrm{opt}}=-m_\alpha\hbar.}
\end{equation}
For the spatially uniform Kittel mode, a single magnon carries a mechanical spin angular momentum of $\hbar$. For a WGM-like magnon mode, an additional contribution to the angular momentum arises from its azimuthal dependence. For brevity, we denote the normalization factor appearing in Eq.~\eqref{eq.5} by $\mathcal{N}_{\nu}=\sqrt{\frac{g\mu_{B}}{M_SV_{m,\nu}}}$. Applying the operators defined in Eq.~\eqref{eq.7} to the magnon mode profile, we obtain:
\begin{equation}
\label{eq.12}
\begin{aligned}
\hat L_z\delta\vec m_\nu&=-i\hbar\frac{\partial}{\partial\phi}\left[\mathcal{N}_\nu\Theta_\nu e^{-im_\nu\phi}\vec e_+\right]\\
&=-m_\nu\hbar \mathcal{N}_\nu\Theta_\nu e^{-im_\nu\phi}\vec e_+=-m_\nu\hbar\delta\vec m_\nu.
\end{aligned}
\end{equation}
Similarly, the action of the spin angular momentum operator gives:
\begin{equation}
\label{eq.13}
\begin{aligned}
\hat S_z\delta\vec m_\nu&=i\hbar\vec e_z\times\left[\mathcal{N}_\nu\Theta_\nu e^{-im_\nu\phi}\vec e_+\right]\\
&=\hbar \mathcal{N}_\nu\Theta_\nu e^{-im_\nu\phi}\vec e_+=\hbar\delta\vec m_\nu.
\end{aligned}
\end{equation}
Consequently, the eigenvalue of the total angular momentum operator for the magnon mode is $J_{z,\nu}^{\mathrm{mag}}=(1-m_\nu)\hbar$. Thus, WGM-like magnon modes have well-defined total angular momentum eigenvalues that generally differ from $\hbar$.

So far, we have considered optical and magnon modes with azimuthal dependencies $e^{-im_\alpha\phi}$ and $e^{-im_\nu\phi}$, respectively. To account for both directions of azimuthal circulation, we introduce the sign parameters $\sigma_\alpha=\pm1$ and $\sigma_\nu=\pm1$, with $m_\alpha,m_\nu\geq0$. Accordingly, the composite optical mode index is extended to $\alpha=(m_\alpha,l_\alpha,p_\alpha,\mathrm{pol}_\alpha,\sigma_\alpha)$, while the composite magnon mode index $\nu$ is now understood to include $\sigma_\nu$ in addition to the remaining mode indices. Thus, modes with opposite circulation directions are assigned different mode indices and may exhibit different spatial profiles and eigenfrequencies. The generalized mode profiles can then be written as:
\begin{subequations}
\label{eq.14}
\begin{align}
&\vec u_\alpha(\rho,\phi,z)=e^{i\sigma_\alpha m_\alpha\phi}\notag\\
&\quad\times\bigl[u_{\rho,\alpha}{(\rho,z)} \vec{e}_{\rho}+u_{\phi,\alpha}{(\rho,z)}\vec{e}_{\phi}+u_{z,\alpha}{(\rho,z)}\vec{e}_z\bigr],\label{eq.14.1}\\
&\delta\vec m_\nu(\rho,\phi,z)=\mathcal{N}_\nu\Theta_\nu(\rho,z)e^{i\sigma_\nu m_\nu\phi}\vec e_+,\label{eq.14.2}
\end{align}
\end{subequations}
where $u_{\rho,\alpha}(\rho,z)$, $u_{\phi,\alpha}(\rho,z)$, and $u_{z,\alpha}(\rho,z)$ are the cylindrical components of the previously introduced dimensionless optical mode profile. For $\sigma_\alpha=\sigma_\nu=-1$, these expressions reduce to the mode profiles considered above.

Applying the total angular momentum operator $\hat J_z$ to the generalized mode profiles yields the corresponding eigenvalues:
\begin{equation}
    \label{eq.15}
    J_{z,\alpha}^{\mathrm{opt}}=\sigma_\alpha m_\alpha\hbar, \qquad J_{z,\nu}^{\mathrm{mag}}=(1+\sigma_\nu m_\nu)\hbar.
\end{equation}
In general, the initial ($i$) and final ($f$) optical modes may have independent circulation indices $\sigma_i$ and $\sigma_f$. The corresponding change in the optical angular momentum is $\Delta J_z^{\mathrm{opt}}=(\sigma_f m_f-\sigma_i m_i)\hbar$. In the anti-Stokes process, a magnon is annihilated, resulting in a change in the magnon angular momentum of $\Delta J_z^{\mathrm{mag}}=-(1+\sigma_\nu m_\nu)\hbar$.

Imposing conservation of total angular momentum, $\Delta J_z^{\mathrm{opt}}+\Delta J_z^{\mathrm{mag}}=0$, we obtain the selection rule:
\begin{equation}
    \label{eq.16}
    \sigma_f m_f-\sigma_i m_i=1+\sigma_\nu m_\nu.
\end{equation}
Similarly, for the Stokes process, in which a magnon is created, the selection rule takes the form:
\begin{equation}
    \label{eq.17}
    \sigma_f m_f-\sigma_i m_i=-(1+\sigma_\nu m_\nu).
\end{equation}
In the  case of copropagating optical modes,where $\sigma_i=\sigma_f=\sigma_o$, these selection rules reduce to the four cases summarized in Table~\ref{tab:selection_rules}.

\begin{table}[t]
\caption{\label{tab:selection_rules}Azimuthal selection rules for copropagating optical modes ($\sigma_i=\sigma_f=\sigma_o$). Here $m_i,m_f,m_\nu\geq 0$ denote the absolute values of the azimuthal mode indices.}

\centering
\begin{ruledtabular}
\begin{tabular}{ccc}

$(\sigma_o,\sigma_\nu)$& Anti-Stokes & Stokes \\
\hline
$(-1,-1)$
& $m_f=m_i-1+m_\nu$
& $m_f=m_i+1-m_\nu$ \\

$(-1,+1)$
& $m_f=m_i-1-m_\nu$
& $m_f=m_i+1+m_\nu$ \\

$(+1,-1)$
& $m_f=m_i+1-m_\nu$
& $m_f=m_i-1+m_\nu$ \\

$(+1,+1)$
& $m_f=m_i+1+m_\nu$
& $m_f=m_i-1-m_\nu$ \\
\end{tabular}
\end{ruledtabular}

\end{table}

The table does not include the case of counter-propagating initial and final optical modes ($\sigma_i\neq\sigma_f$), for which the general selection rules, Eqs.~\eqref{eq.16} and \eqref{eq.17}, must be applied directly.

\subsection{\label{sec.2.4} Optomagnonic Coupling Coefficients}
Substituting the generalized magnon mode profile given by Eq.~\eqref{eq.14.2}, into the expressions for the coupling coefficients, Eqs.~\eqref{eq.4.1} and ~\eqref{eq.4.2}, we obtain:
\begin{subequations}
\label{eq.18}
\begin{align}
G_{fi,\nu}^{(+)}&=C_{fi,\nu}V_{int}^{(+)},\label{eq.18.1}\\
G_{fi,\nu}^{(-)}&=C_{fi,\nu}V_{int}^{(-)},\label{eq.18.2}
\end{align}
\end{subequations}
where $C_{fi,\nu}=-\frac{ifM_s}{2\varepsilon_r}\sqrt{\frac{\omega_i\omega_f}{V_{o,i}V_{o,f}}}\sqrt{\frac{g\mu_B}{M_sV_{m,\nu}}}$ is a common prefactor, and
\begin{subequations}
\label{eq.19}
\begin{align}
V_{int}^{(+)}&=\int_{V_{mag}}\left[\vec u_f^*(\vec r)\times\vec u_i(\vec{r})\right]\cdot\Theta_\nu(\rho,z)e^{i\sigma_\nu m_\nu\phi}\vec e_+\,dV,\label{eq.19.1}\\
V_{int}^{(-)}&=\int_{V_{mag}}\left[\vec u_f^*(\vec r)\times\vec u_i(\vec{r})\right]\cdot\Theta_\nu^*(\rho,z)e^{-i\sigma_\nu m_\nu\phi}\vec e_-\,dV.\label{eq.19.2}
\end{align}
\end{subequations}
Here, $V_{int}^{(+)}$ and $V_{int}^{(-)}$ are the interaction overlap integrals for the anti-Stokes and Stokes processes, respectively.

To illustrate the evaluation of these integrals, we consider an initial quasi-TM mode $\vec{u}_i=u_{z,i}(\rho,z)e^{i\sigma_i m_i\phi}\vec{e}_z,$ and a final quasi-TE mode $\vec{u}_f=e^{i\sigma_f m_f\phi}\left[u_{\rho,f}(\rho,z)\vec{e}_\rho+u_{\phi,f}(\rho,z)\vec{e}_\phi\right]$. We then introduce the following complex polarization-overlap densities:
\begin{subequations}
\label{eq.20}
\begin{align}
P_+(\rho,z)&=\frac{u_{z,i}(\rho,z)}{\sqrt{2}}\left[u_{\phi,f}^*(\rho,z)-iu_{\rho,f}^*(\rho,z)\right],
\label{eq.20.1}\\
P_-(\rho,z)&=\frac{u_{z,i}(\rho,z)}{\sqrt{2}}\left[u_{\phi,f}^*(\rho,z)+iu_{\rho,f}^*(\rho,z)\right].
\label{eq.20.2}
\end{align}
\end{subequations}

For the anti-Stokes process, the interaction overlap integral takes the form:
\begin{equation}
\label{eq.21}
\begin{aligned}
V_{int}^{(+)}&=\int_{S_{mag}}P_+(\rho,z)\Theta_\nu(\rho,z)\rho~d\rho~dz\\
&\quad\times\int_0^{2\pi}e^{i[\sigma_i m_i-\sigma_f m_f+1+\sigma_\nu m_\nu]\phi}~ d\phi.
\end{aligned}
\end{equation}
where $S_{mag}$ denotes the cross-sectional area of the magnetic material in the radial–axial plane. When the general selection rule in Eq.~\eqref{eq.16} is satisfied, the azimuthal exponential factor becomes unity, and integration over $\phi$ yields $2\pi$. Consequently,
\begin{equation}
\label{eq.22}
V_{int}^{(+)}=2\pi\int_{S_{mag}}P_{+}(\rho,z)\Theta_\nu(\rho,z)\rho\,d\rho\,dz.
\end{equation}
Similarly, for the Stokes process, when the selection rule given by Eq.~\eqref{eq.17} is satisfied, the interaction overlap integral becomes:
\begin{equation}
\label{eq.23}
V_{int}^{(-)}=2\pi\int_{S_{mag}}P_{-}(\rho,z)\Theta_\nu^*(\rho,z)\rho\,d\rho\,dz.
\end{equation}
If the selection rules are not satisfied, the azimuthal integrals vanish identically for an ideal axisymmetric system.
\section{Numerical simulation}
\label{sec:numerics}
The optomagnonic interaction in a microdisk is determined by three quantities that can be computed separately: the optical whispering-gallery modes, the magnon mode, and the overlap integral that defines the interaction strength. This section reports calculations for idealized YIG disks of thickness $h = 1~\mu\mathrm{m}$ surrounded by air. The disk radii are $R = 20$, $30$, $40$ and $50~\mu\mathrm{m}$. This geometry is motivated by recent advances in the fabrication of iron-garnet disk resonators on a pedestal \cite{yambe2026high}. We believe that such a geometry can be fabricated from an epitaxially grown YIG film on a crystalline gadolinium-gallium substrate (GGG) \cite{kupchinskaya2024magneto} or yttrium scandium gallium aluminum garnet (YSGAG) \cite{serha2026ideal}. Such structure could minimize optical leakage into the supporting material while retaining the low intrinsic magnetic damping of high-quality YIG films. The optical wavelengths were selected within S, C and L optical bands (telecommunication region), where YIG is transparent except for weak absorption.
    
\subsection{\label{sec.3.1} Optical Whispering-Gallery Modes}
The optical modes of all resonators are obtained as eigenmodes of a bent dielectric waveguide with a corresponding bend radius $R$. The effective refractive indices of the fundamental TE and TM modes were obtained using finite-element method (FEM) in an axisymmetrical configuration. Perfectly matched layers (PMLs) were placed sufficiently far from the resonator to absorb leaked electromagnetic energy. To approximate a suspended microdisk, the supporting pedestal and substrate were neglected in the simulations. The refractive index of YIG was assumed to be wavelength-independent and set to $n=2.2 + i\cdot10^{-6}$  which is valid for S, C and L optical bands \cite{demirchyan2026magnon}. Table \ref{tab:neff} summarizes $\mathrm{Re}(n_{eff})$ of the fundamental optical modes for the considered disk radii.
    
\begin{table}[ht]
\caption{\label{tab:neff}Real effective index of the TE and TM whispering-gallery resonances nearest $1.55~\mu\mathrm{m}$.}
    \begin{ruledtabular}
    \begin{tabular}{ccc}
    $R$  & TE & TM \\ ($\mu$m)& &\\
    \hline
    20 & 1.9775 & 1.9510 \\
    30 & 2.0098 & 1.9802 \\
    40 & 2.0282 & 1.9964 \\
    50 & 2.0397 & 2.0070 \\
    \end{tabular}
    \end{ruledtabular}
\end{table}
The resonance condition for each polarization depends on $n_{\mathrm{eff},\alpha}$ and has the following form \cite{bogaerts2018silicon}:
\begin{equation}
\label{eq.24}
m_{\alpha}\lambda_{\alpha} = 2\pi R n_{\mathrm{eff},\alpha}(\lambda_{\alpha}).
\end{equation}

\begin{figure*}[hbtp]
\centering
\includegraphics[width=0.75\textwidth]{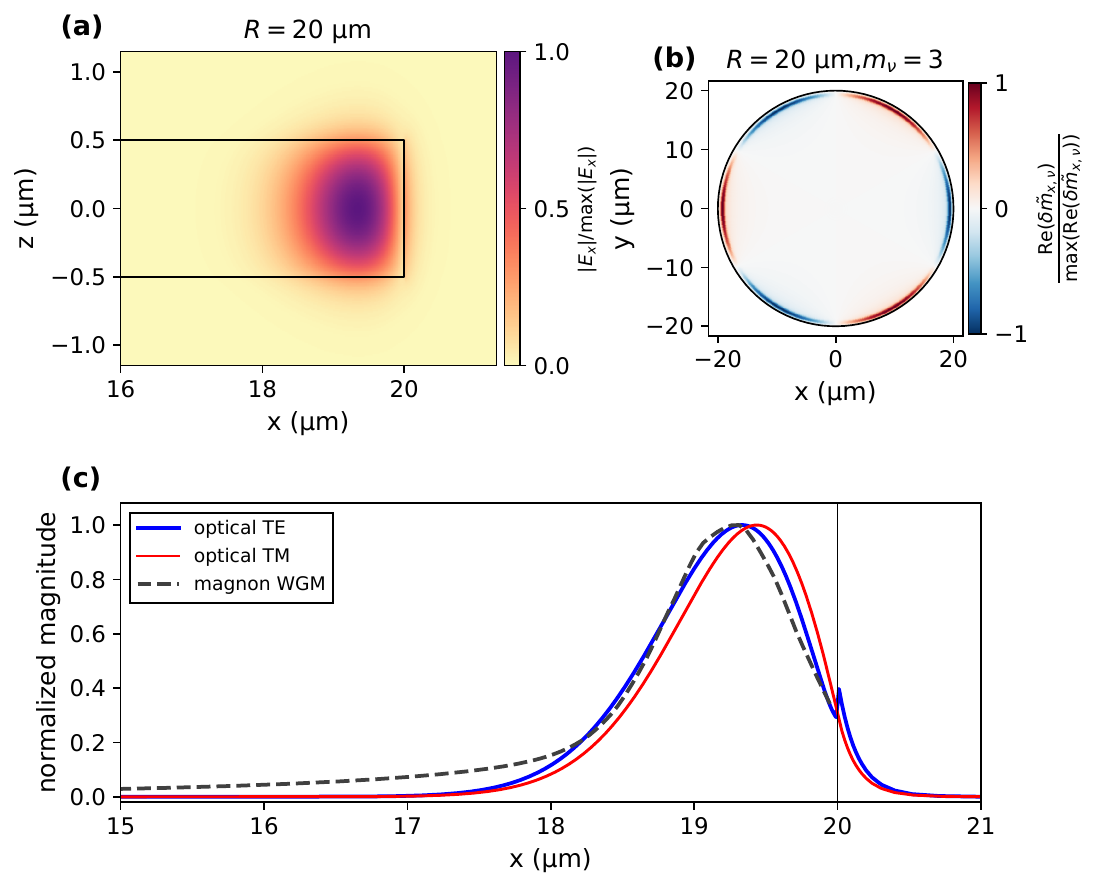}
\caption{\label{fig:modes}Spatial profiles of optical and magnon modes in a YIG disk of radius $R=20~\mu\mathrm{m}$ and thickness $h=1~\mu\mathrm{m}$. (a) Normalized magnitude of the electric-field component $|E_x|$ of the TE mode in the $(x,z)$ plane. The black outline indicates the YIG cross-section. (b) Normalized absolute value of the real part of the transverse magnetization component $\delta\widetilde m_{x,\nu}$ for a WGM-like magnon mode with azimuthal index $m_\nu=3$. (c) Radial profiles of the TE and TM optical-field amplitudes and the magnon-mode amplitude, each normalized to its own maximum value at $z=0$.}
\end{figure*}

Figure \ref{fig:modes}(a) shows the typical spatial distribution of the normalized radial electric-field component  $|E_{\rho}|$ for a quasi-TE mode in a disk with $R=20~\mu m$. The field is confined predominantly within the YIG film, $|z| \le h/2 = 0.5~\mu\mathrm{m}$, and is concentrated within approximately $1~\mu\mathrm{m}$ of the rim. Only a small fraction of the optical field leaks outside the resonator, in a sharp contrast with the systems on a substrate \cite{demirchyan2026magnon}.

For the Kittel magnon mode, optomagnonic scattering between copropagating optical modes is allowed only when their azimuthal indices differ by unity \cite{demirchyan2026magnon}. This selection rule restricts the choice of TE and TM optical mode pairs. Owing to their different effective refractive indices, the corresponding mode frequencies determined by Eq.~\eqref{eq.24} can differ by several terahertz, as shown in Table~\ref{tab:kittel-cband}.
    
\begin{table}[ht]
\caption{\label{tab:kittel-cband}TE--TM pair with $|m_{\mathrm{TE}}-m_{\mathrm{TM}}|=1$ of smallest $|\Delta f|$ inside the computed C band, $1530$--$1565~\mathrm{nm}$. Frequencies are cyclic.}
    \begin{ruledtabular}
    \begin{tabular}{cccccccc}
    $R$ & $m_{\mathrm{TE}}$ & $m_{\mathrm{TM}}$ &
    $\lambda_{\mathrm{TE}}$ & $\lambda_{\mathrm{TM}}$ &
    $f_{\mathrm{TE}}$ & $f_{\mathrm{TM}}$ & $|\Delta f|$ \\
    ($\mu$m) & & & (nm) & (nm) & (THz) & (THz) & (THz) \\
    \hline
    20 & 161 & 160 & 1544.44 & 1534.98 & 194.111 & 195.307 & 1.196 \\
    30 & 245 & 244 & 1546.87 & 1532.20 & 193.806 & 195.662 & 1.855 \\
    40 & 329 & 328 & 1549.40 & 1532.09 & 193.489 & 195.676 & 2.186 \\
    50 & 413 & 412 & 1551.56 & 1532.63 & 193.220 & 195.606 & 2.386 \\
    \end{tabular}
    \end{ruledtabular}
\end{table}

\begin{table*}[htbp]
\caption{\label{tab:wgm-pair}Selected TE--TM optical mode pairs with small frequency separations and the corresponding WGM-like magnon azimuthal indices satisfying the Stokes or anti-Stokes selection rules for $\sigma_\nu=-1$, with the quasi-TM mode taken as the initial state and the quasi-TE mode as the final state. Here, $\sigma_o$ denotes the common circulation direction of the optical modes. Frequencies are cyclic.}
    \begin{ruledtabular}
    \begin{tabular}{ccrccccccc}
    $R$ & $m_{\nu}$& $\sigma_{o}$ & $m_{\mathrm{TE}}$ & $m_{\mathrm{TM}}$ &
    $\lambda_{\mathrm{TE}}$ & $\lambda_{\mathrm{TM}}$ &
    $f_{\mathrm{TE}}$ & $f_{\mathrm{TM}}$ & $|\Delta f|$ \\
    ($\mu$m) & & & & & (nm) & (nm) & (THz) & (THz) & (GHz) \\
    \hline
    20 & 3 & -1& 166 & 164 & 1502.44 & 1502.50 & 199.537 & 199.529 & 7.33 \\
    30 & 5 & +1&233 & 229 & 1618.90 & 1618.88 & 185.183 & 185.185 & 1.60 \\
    40 & 6 & -1&336 & 331 & 1519.86 & 1519.91 & 197.250 & 197.244 & 5.86 \\
    50 & 8 & +1&403 & 396 & 1586.76 & 1586.73 & 188.933 & 188.937 & 3.90 \\
    \end{tabular}
    \end{ruledtabular}
\end{table*}

This restriction can be relaxed by employing WGM-like magnon modes, which enable coupling between optical modes with nonadjacent azimuthal indices. Table~\ref{tab:wgm-pair} presents selected TE and TM optical mode pairs with the lowest frequency difference $\Delta f$. For copropagating optical modes with $\sigma_\nu=-1$, the anti-Stokes selection rule applies for $R=20~\mu\mathrm{m}$ and $40~\mu\mathrm{m}$, whereas the Stokes selection rule applies for $R=30~\mu\mathrm{m}$ and $50~\mu\mathrm{m}$, taking the quasi-TM mode as the initial state and the quasi-TE mode as the final state. The corresponding magnon azimuthal indices are $m_\nu=3,5,6$, and $8$, with optical circulation directions $\sigma_o=-1,+1,-1$, and $+1$, respectively. Notably, the frequency separations between the selected optical modes do not exceed $10~\mathrm{GHz}$, making the triple-resonance condition potentially accessible through magnetic-field tuning of the magnon frequencies.

Low optical losses are critical for efficient optomagnonic conversion. Resonators surrounded by homogeneous media with high optical contrast possess the lowest mode-leakage losses \cite{bogaerts2018silicon}. Consequently, the quality factor and decay rates depend mainly on the absorption coefficient of the material. As a result, these parameters can be obtained from imaginary part of the mode's effective refractive index. For simplicity, we first consider the quasi-TE optical modes and omit the optical mode index $\alpha$ in the following expressions. In our calculations, $\mathrm{Im}(n_{eff}) \sim 10^{-6}$ ($\alpha_{o} \sim 0.1~\mathrm{cm^{-1}}$) which is equivalent to $0.43~\mathrm{dB\,cm}^{-1}$. Assuming that the group refractive index $n_g$ can be approximated by the real part of the effective refractive index, $n_g\simeq\operatorname{Re}(n_{\mathrm{eff}})$, the intrinsic optical quality factor and the corresponding energy decay rate can be estimated as:

\begin{equation}
\label{eq.25}
Q_{o,\mathrm{int}}= \frac{2\pi \operatorname{Re}(n_{\mathrm{eff}})}{\alpha_{o} \lambda},
\qquad
\kappa_{o,\mathrm{int}}= \frac{\omega_o}{Q_{o,\mathrm{int}}}= \frac{c \alpha_{o}}{\mathrm{Re}(n_{\mathrm{eff}})},
\end{equation}
where $\omega_{o}$ is the angular frequency of the  optical mode. Since $\alpha_{o}$ is nearly independent of the disk radius $R$, the radius dependence of $Q_{o,\mathrm{int}}$ is primarily determined by the radius dependence of $n_{\mathrm{eff}}$. For the TE resonance nearest to $1.55~\mu\mathrm{m}$,
\begin{equation}
\label{eq.26}
\begin{aligned}
Q_{o,\mathrm{int}}
  &= ( 8.0,\ 8.1,\ 8.2,\ 8.3) \times 10^{5}, \\
\kappa_{o,\mathrm{int}}/2\pi
  &=  0.241,\ 0.237,\ 0.235,\ 0.234~\mathrm{GHz},
\end{aligned}
\end{equation}
for $R = 20$, $30$, $40$ and $50~\mu\mathrm{m}$, respectively. The corresponding TM values differ by less than two percent. The dependence of $Q_{o,\mathrm{int}}$ and $\kappa_{o,\mathrm{int}}$ on the disk radius is presented in Appendix \ref{App.D}.

\subsection{\label{sec.3.2} WGM-like Magnon Modes}
The resonance frequencies and spatial profiles of magnon modes in YIG disks were determined from micromagnetic simulations performed using mumax+~\cite{moreels2026mumax+}, which solves the Landau--Lifshitz--Gilbert equation using the finite-difference method.

The following YIG parameters were used: saturation magnetization $M_s=140~\mathrm{kA/m}$, exchange stiffness $A_{\mathrm{ex}}=4\times10^{-12}~\mathrm{J/m}$, Gilbert damping parameter $\alpha_G=10^{-4}$, and first-order cubic magnetocrystalline anisotropy constant $K_{c1}=-610~\mathrm{J/m^3}$. These values are consistent with the range of YIG parameters used in micromagnetic studies~\cite{morrison2024coherent}. A relatively large Gilbert damping parameter was chosen to accelerate numerical relaxation. However, recent advances in YIG film fabrication have enabled the production of ultra-low-damping films with linewidths of 1 MHz or less \cite{kosen2019microwave,serha2026ideal}. The $z$-axis was perpendicular to the disk plane, with a cubic anisotropy axis along $z$. The initial magnetization was uniform and oriented along $z$.

Four YIG disks of thickness $1\,\mu\mathrm{m}$ and radii listed in Table~\ref{tab:msw-four-disks} were considered. Each disk was discretized into $512\times512\times8$ cells. The convergence of the calculated magnon frequencies and effective mode volumes with respect to the spatial discretization was verified. A perpendicular external field was supplemented by an idealized, radially symmetric Gaussian field well to control the radial localization of magnon modes. The static field was modeled as follows:
\begin{equation}
\label{eq.27}
B_z(\rho)=B_{\mathrm{ext}}-\Delta B\exp\left[-\frac{(\rho-\rho_0)^2}{2w_B^2}\right],
\end{equation}
where $B_{\mathrm{ext}}$ is the uniform bias field, $\Delta B=100~\mathrm{mT}$ is the depth of the well, and $\rho_0$ and $w_B$ are its radial position and width parameter, respectively. The values of $B_{\mathrm{ext}}$, $\rho_0$, and $w_B$ are given in Table~\ref{tab:msw-four-disks}. The position and width of the field well were chosen to spatially align localized magnon modes with the region of strongest overlap between the TE and TM optical modes. The well depth provided sufficient localization in the model, while $B_{\mathrm{ext}}$ was adjusted for each disk to bring the magnon frequency close to the corresponding TE--TM frequency separation (Table~\ref{tab:wgm-pair}). The remaining frequency mismatch can be eliminated by fine-tuning the external magnetic field. For all considered disks, the equilibrium magnetization remained predominantly aligned along the $z$-axis, with only minor deviations near the disk edges.

A region of reduced static magnetic field can act as a potential well, enabling the spatial localization of magnon modes. The formation of discrete eigenmodes localized within a parabolic magnetic potential well was investigated in Ref.~\onlinecite{tartakovskaya2016spin}. The experimental feasibility of creating a spatially nonuniform static magnetic field in YIG was demonstrated in Ref.~\onlinecite{chumak2010all} using a metallic meander structure placed above a YIG waveguide. Furthermore, in Ref.~\onlinecite{lee2010nanoscale} demonstrated the localization of spin-wave modes in a perpendicularly magnetized permalloy film using the stray field of a micromagnetic probe. The resulting magnetic potential well had a depth of approximately 120 mT and a submicrometer characteristic width, comparable to the parameters adopted in our simulations.

Spin dynamics was excited by a spatially nonuniform broadband field:
\begin{equation}
\label{eq.28}
\vec{B}_{\mathrm{exc}}(\rho,\phi,t)=B_{\mathrm{exc},0}\sin\left(\frac{\pi \rho}{2R}\right)\cos(m_{\nu}\phi)\frac{\sin(2\pi f_{\max}t)}{2\pi f_{\max}t}\,\vec{e}_x,
\end{equation}
where $B_{\mathrm{exc},0}=1\,\mathrm{mT}$, $R$ is the disk radius, $m_\nu$ is the azimuthal index selected according to the angular-momentum selection rule $m_{\nu}=|m_{\mathrm{TE}}-m_{\mathrm{TM}}|+1$ for the corresponding optical mode pair in Table~\ref{tab:wgm-pair}, and $f_{\max}=15~\mathrm{GHz}$. The selected values of $m_{\nu}$ are listed in Table~\ref{tab:msw-four-disks}. The magnetization was sampled every $\Delta t=31.25~\mathrm{ps}$ over $T=40~\mathrm{ns}$.

Since the excitation field has an azimuthal dependence of $\cos(m_\nu\phi)$, it contains both azimuthal harmonics $e^{\pm im_\nu\phi}$ and can excite magnon modes with opposite circulation directions. Following the definition in Appendix~\ref{App.C}, we employ the circular polarization approximation, which was verified numerically,in which the positive-frequency magnon response is predominantly polarized along $\vec{e}_+$. We first introduce the circular component of the numerically calculated dynamic magnetization:
\begin{equation}
\label{eq.29}
\delta m_+^{\mathrm{num}}(\vec r,t)=\frac{\delta m_x^{\mathrm{num}}(\vec r,t)-i\delta m_y^{\mathrm{num}}(\vec r,t)}{\sqrt{2}}.
\end{equation}

At the selected magnon resonance frequency $\omega_\nu$, the corresponding unnormalized complex circular component is given by
\begin{equation}
\label{eq.30}
\delta\widetilde m_{+,\nu}(\vec r)=\frac{\delta\widetilde m_{x,\nu}(\vec r)-i\delta\widetilde m_{y,\nu}(\vec r)}{\sqrt{2}},
\end{equation}
where the unnormalized complex components $\delta\widetilde m_{j,\nu}$ are defined by Eq.~\eqref{eq.C3}.

Since the excitation field contains both azimuthal harmonics, the resulting complex response can be expressed approximately as:
\begin{equation}
\label{eq.31}
\delta\widetilde m_{+,\nu}(\rho,\phi,z)\approx F_\nu^{(-)}(\rho,z)e^{-im_\nu\phi}+F_\nu^{(+)}(\rho,z)e^{im_\nu\phi},
\end{equation}
where $F_\nu^{(-)}$ and $F_\nu^{(+)}$ describe the spatial profiles of the two opposite azimuthal harmonics. The numerical calculations confirmed that the complex spatial profiles of these two harmonics are approximately equal, $F_\nu^{(+)}(\rho,z)\simeq F_\nu^{(-)}(\rho,z)$, the circular magnetization component can be approximated as:
\begin{equation}
\label{eq.32}
\delta\widetilde m_{+,\nu}(\rho,\phi,z)\approx 2F_\nu(\rho,z)\cos(m_\nu\phi),
\end{equation}
where $F_\nu(\rho,z)=F_\nu^{(-)}(\rho,z)$ is the spatial profile of the harmonic with $\sigma_\nu=-1$, as defined in Appendix~\ref{App.C}.

This allows the relevant azimuthal harmonic to be extracted using a cosine projection, without storing the complete spatial magnetization distribution at every time step, substantially reducing memory consumption. For each radial bin $k$ of the Cartesian computational grid and each vertical layer $z$, the cosine coefficients of the transverse magnetization components  were determined using the least-squares method:
\begin{equation}
\label{eq.33}
A_j(\rho_k,z,t)=\frac{\displaystyle\sum_{a\in k}\delta m_j^{\mathrm{num}}(\vec r_a,t)\cos(m_\nu\phi_a)}{\displaystyle\sum_{a\in k}\cos^2(m_\nu\phi_a)},\qquad j=x,y.
\end{equation}
Here, $a$ denotes a computational cell belonging to radial bin $k$ within a given vertical layer, and $\phi_a$ is its azimuthal coordinate. The denominator accounts for the nonuniform azimuthal sampling of the Cartesian grid. Radial bins with denominators close to zero were excluded from the analysis. The cosine projection coefficients $A_j(\rho_k,z,t)$ were then Fourier transformed in time at the selected magnon resonance frequency $\omega_{\nu}$:
\begin{equation}
\label{eq.34}
A_{j,\nu}(\rho_k,z)=\frac{1}{T}\int_0^TA_j(\rho_k,z,t)e^{i\omega_\nu t}\,dt,\qquad j=x,y.
\end{equation}
Using the circular polarization approximation and the assumed equality of the two opposite azimuthal harmonics, the spatial profile
of the harmonic with $\sigma_\nu=-1$ was obtained as:
\begin{equation}
\label{eq.35}
F_\nu(\rho_k,z)\simeq\frac{A_{x,\nu}(\rho_k,z)-iA_{y,\nu}(\rho_k,z)}{2\sqrt{2}}.
\end{equation}
The factor of $1/2$ accounts for the equal contributions of the two opposite azimuthal harmonics, while the factor of $1/\sqrt{2}$ follows from the definition of the circular magnetization component. The extracted profile was subsequently normalized according to the procedure described in Appendix~\ref{App.C}.

\begin{figure}[t!]
    \centering
    \includegraphics[width=\linewidth]{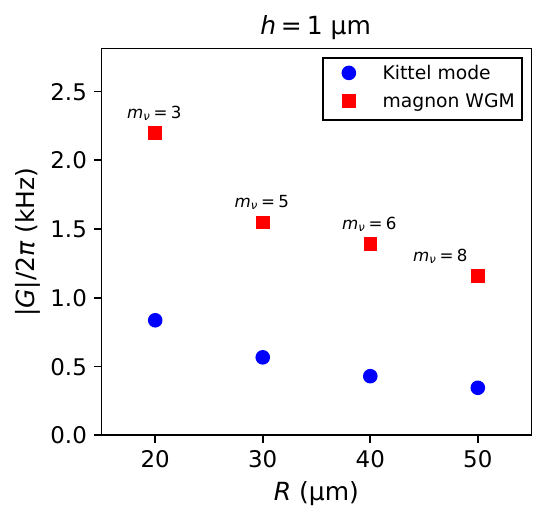}
    \caption{\label{fig:G}Coupling constant as a function of YIG disk radius for Kittel and magnon whispering gallery modes.}
\end{figure}

A representative spatial distribution of the magnon whispering gallery modes with azimuthal index $m_{\nu}=3$ in a YIG disk of radius $R=20~\mu\mathrm{m}$ is shown in Fig. \ref{fig:modes}(b). The dynamic component of the magnetization is confined near air-YIG boundary confirming the nature of the mode. Figure \ref{fig:modes}(c) shows normalized distributions of both optical and magnon modes. A high degree of overlap is crucial for effective coupling between the modes.

The resonance spectrum was obtained by Fourier transforming these coefficients in time at each $(\rho,z)$ point and taking the maximum spectral amplitude over the spatial grid at each frequency. Resonances were identified from spectral peaks, and the mode profiles were reconstructed from the corresponding complex Fourier amplitudes.

\begin{table}[htbp]
\centering
\caption{\label{tab:msw-four-disks}Magnon whispering gallery mode properties in $1\,\mu\mathrm{m}$-thick YIG disks. $B_{\mathrm{ext}}$ is the uniform bias field, $\rho_0$ and $w_B$ are the Gaussian well parameters. The well depth is $\Delta B=100\,\mathrm{mT}$. Here, $f_{\nu}=\omega_{\nu}/2\pi$ is the magnon frequency.}

\begin{ruledtabular}
\begin{tabular}{cccccccc}
$R$  & $m_{\nu}$ &
$\rho_0$ & $w_B$ &
$B_{\mathrm{ext}}$ & $f_{\nu}$ &
$V_{m,\nu}$ & $Q_{m,\nu}$ \\ ($\mu\mathrm{m}$)& & ($\mu\mathrm{m}$) & ($\mu\mathrm{m}$) & (mT) &  (GHz) & ($\mu\mathrm{m}^{3}$)&
\\
\hline
20 & 3 & 19.3 & 0.37 & 447.89 & 7.33 & 17.97 & 130 \\
30 & 5 & 29.2 & 0.42 & 257 & 1.484 & 19.02 & 20 \\
40 & 6 & 39.2 & 0.46 & 403 & 5.758 & 43.11 & 80 \\
50 & 8 & 49.1 & 0.49 & 342 & 3.993 & 45.41 & 40 \\
\end{tabular}
\end{ruledtabular}
\end{table}
For the disk with a radius of $R=20~\mu\mathrm{m}$, we performed the fine-tuning of the external bias field discussed above, bringing the magnon frequency into resonance with the frequency separation of the corresponding optical modes and thereby satisfying the triple-resonance condition.

The spectral quality factors were estimated as $Q_{m,\nu}=f_{\nu}/\Delta f_{\nu}$, where $\Delta f_{\nu}$ is the full width at half maximum of a Fourier-spectral peak. The resulting values are summarized in Table~\ref{tab:msw-four-disks}.  Since the finite record length $T=40~\mathrm{ns}$ gives a Fourier-bin spacing of $25~\mathrm{MHz}$, the linewidths are resolved by only a few bins; therefore, the estimated quality factors should be regarded as approximate.
\begin{figure*}[t!]
\centering
\includegraphics[width=0.75\textwidth]{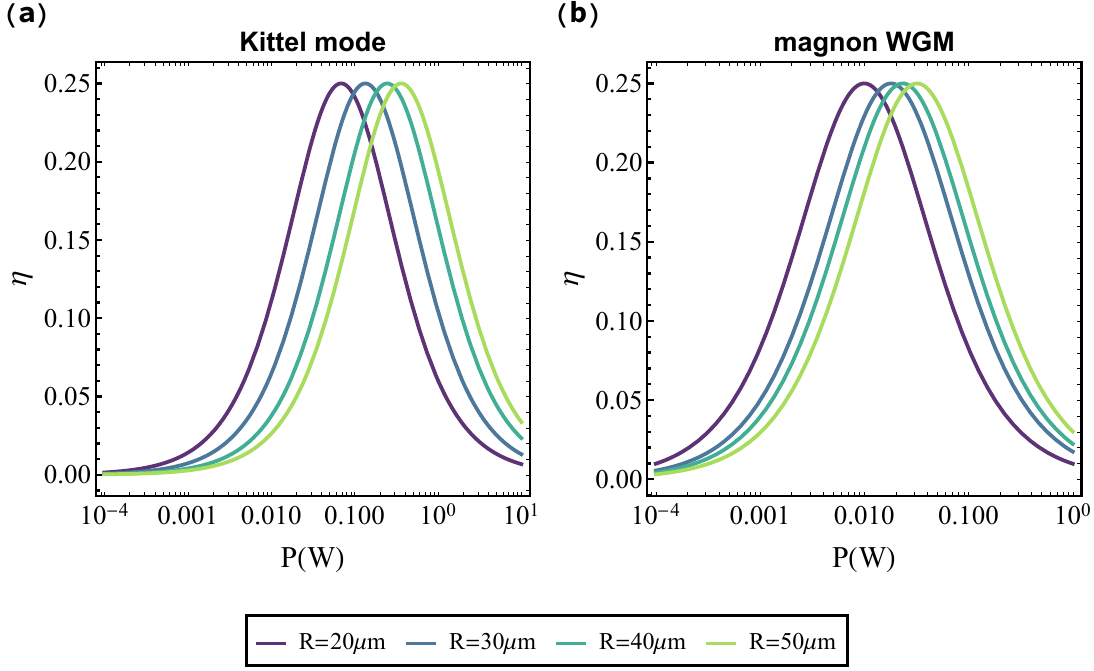}
\caption{\label{fig:eta}Microwave-to-optical conversion efficiency as a function of the incident optical pump power for YIG microdisks of different radii for: (a) Kittel mode; (b) Whispering-gallery-like magnon mode. For the Kittel mode, ideal triple-resonance conditions is assumed for comparison. In both cases, the intrinsic optical and magnon decay rates are taken as $\kappa_{o,\mathrm{int}}/2\pi \approx
0.23$--$0.24~\mathrm{GHz}$ and $\kappa_{m,\mathrm{int}}/2\pi =1~\mathrm{MHz}$, respectively. Under critical-coupling conditions, each curve reaches a maximum external conversion efficiency of 25\% at $C_{om}=1$.}

\end{figure*}
\subsection{\label{sec.3.3} Coupling constants and conversion efficiency}

The optomagnonic interaction between optical WGMs and WGM-like magnon modes is governed by the selection rules summarized in Table~\ref{tab:selection_rules}. For each disk radius, we select the TE--TM optical mode pair with the smallest frequency separation $|\Delta f|=|f_{\mathrm{TE}}-f_{\mathrm{TM}}|$ among the considered pairs satisfying the selection rules. The vacuum optomagnonic coupling rate $G$ for copropagating TE and TM optical modes was calculated from the overlap integrals of the normalized optical and magnon mode profiles (Eqs.~\eqref{eq.22} and \eqref{eq.23}). In our calculations we used magneto-optical constant value $f=2.71\cdot10^{-9}~\mathrm{m/A}$ which is valid for YIG at $\sim1.55~\mu\mathrm{m}$ \cite{graf2018cavity}.

Figure~\ref{fig:G} shows the dependence of $G$ on the YIG disk radius. For the Kittel mode, the coupling rates were calculated using the TE--TM optical mode pairs listed in Table~\ref{tab:kittel-cband}, whereas for WGM-like magnon modes, the optical mode pairs from Table~\ref{tab:wgm-pair} were used. The coupling rates calculated for the Kittel mode are similar to the results obtained in Ref.~\onlinecite{demirchyan2026magnon}. For WGM-like magnon modes, the coupling rate is enhanced by a factor of 2.6--3.4 relative to that for the Kittel mode in the same disk. The largest enhancement factor of approximately 3.36 is obtained for $R=50~\mu\mathrm{m}$. The calculated coupling rates and enhancement factors are summarized in Table~\ref{tab:enhancement}.

This enhancement is primarily attributed to the smaller effective mode volume of WGM-like magnons, which are localized near the disk periphery. In contrast, the spatially uniform Kittel mode occupies the entire disk volume. According to Eq.\eqref{eq.5}, the reduced magnon mode volume increases the dynamic magnetization amplitude associated with a single magnon. However, the optomagnonic coupling rate also depends on the spatial and polarization overlap between the optical and magnon modes, as described by Eqs.\eqref{eq.18}--\eqref{eq.23}. The localization of WGM-like magnons modifies this overlap integral, so the coupling enhancement does not scale solely with inverse square root of the magnon mode volume. Furthermore different TE--TM optical mode pairs are considered for the Kittel and WGM-like magnon modes, and the corresponding optical mode volumes and field distribution also affect the coupling strength.    

\begin{table}[htbp]
\caption{\label{tab:enhancement}Enhancement of the single-photon coupling for a whispering-gallery magnon relative to the Kittel mode of the same disk, $h=1~\mu\mathrm{m}$.}
\begin{ruledtabular}
\begin{tabular}{ccccc}
$R$ & $m_{\nu}$ & $|G_{\mathrm{Kittel}}|/2\pi$  & $|G_{\mathrm{WGM}}|/2\pi$  & $|G_{\mathrm{WGM}}|/|G_{\mathrm{Kittel}}|$\\($\mu$m)& &(kHz)& (kHz)& \\
\hline
20 & 3 & 0.836 & 2.197 & 2.63 \\
30 & 5 & 0.567 & 1.548 & 2.73 \\
40 & 6 & 0.429 & 1.392 & 3.24 \\
50 & 8 & 0.345 & 1.159 & 3.36 \\
\end{tabular}
\end{ruledtabular}
\end{table}
Microwave-to-optical conversion is determined by coupling constant $G$, the total optical  and magnon energy decay rates, and incident optical pump power $P$. Under triple-resonance conditions, the efficiency is given by \cite{han2021microwave}:
\begin{equation}
    \label{eq.36}
    \eta_{om} = \eta_o \eta_m \frac{4C_{om}}{(1+C_{om})^2},
\end{equation}
where $C_{om}=\frac{4G^2N}{\kappa_o\kappa_m}$ is the pump-enhanced optomagnonic cooperativity and $N$ is the mean intracavity photon number. The total decay rates are defined as $\kappa_o=\kappa_{o,\mathrm{ext}}+\kappa_{o,\mathrm{int}}$ and $\kappa_m=\kappa_{m,\mathrm{ext}}+\kappa_{m,\mathrm{int}}$. For simplicity, we assume comparable decay rates for the pumped and scattered optical modes. The mean intracavity photon number is:
\begin{equation}
    N = \frac{\kappa_{o,\mathrm{ext}}}{(\omega_p-\omega_o)^2+(\kappa_o/2)^2}\frac{P}{\hbar \omega_p},
\end{equation}
where $\omega_p$ and $\omega_o$ are the pump and optical resonance angular frequencies. The extraction factors $\eta_o=\frac{\kappa_{o,ext}}{\kappa_o}$ and $\eta_m=\frac{\kappa_{m,ext}}{\kappa_m}$  given by the ratio between the external coupling rates and the total dissipation rates  of the optical and the magnon modes, respectively.

High conversion efficiency requires large extraction factors and cooperativity close to unity. However, increasing the external coupling rates also increases the total decay rates, making unit cooperativity more difficult to achieve and requiring much higher pump power. We therefore consider the critical-coupling regime, in which $\kappa_{o,\mathrm{ext}}=\kappa_{o,\mathrm{int}}$ and $\kappa_{m,\mathrm{ext}}=\kappa_{m,\mathrm{int}}$. In this case, $\eta_o=\eta_m=1/2$, and the maximum external conversion efficiency is $\eta_{om}^{\mathrm{max}}=1/4$ at $C_{om}=1$. For resonant optical pumping, $\omega_p=\omega_o$, the mean intracavity photon number under critical coupling becomes $N=2P/(\hbar\omega_o\kappa_o)$. For the conversion-efficiency calculations, we assume an intrinsic magnon linewidth $\kappa_{m,\mathrm{int}}/2\pi=1~\mathrm{MHz}$ \cite{kosen2019microwave,serha2026ideal}. This value is assumed independently of the approximate spectral quality factors reported in Table~\ref{tab:msw-four-disks}, which are limited by the finite simulation time. The intrinsic optical decay rates $\kappa_{o,\mathrm{int}}/2\pi$ are approximately 0.23--0.24~GHz, as calculated in Sec.~\ref{sec.3.1}. Under critical coupling, the total optical and magnon decay rates are twice their intrinsic values.

Figure~\ref{fig:eta} shows the calculated conversion efficiency $\eta_{om}$ as a function of the incident optical pump power for YIG microdisks of different radii. For comparison, the conversion efficiency of the Kittel mode is evaluated assuming ideal triple-resonance conditions, although the corresponding optical mode pairs exhibit frequency separations far exceeding the accessible magnon frequencies. The maximum conversion efficiency of 25\% is reached at unit cooperativity, $C_{om}=1$. The required pump power is substantially lower for WGM-like magnons than for the Kittel mode. The corresponding pump powers and their ratios are summarized in Table~\ref{tab:p-unity}. For WGM-like magnons, unit cooperativity is achieved at incident pump powers ranging from approximately 10 to $32~\mathrm{mW}$, representing a reduction by factors of 6.9--11.3 compared with the pump powers required for Kittel magnons. This reduction is primarily attributed to the enhanced vacuum optomagnonic coupling rate $G$, resulting mainly from the reduced effective magnon mode volume.

Notably, for $R < 50~\mu$m the required power decreases with decreasing radius, in contrast to the trend reported for YIG disks and rings fabricated on a substrate~\cite{demirchyan2026magnon}. We ascribe this behavior to the high optical quality factor of the pedestal-supported resonators, which, unlike that of substrate-bound structures, is not limited by the leakage of the optical mode into the substrate.

\begin{table}[htbp]
  \centering
  \caption{\label{tab:p-unity}Incident optical pump power required to reach unit cooperativity ($C_{om}=1$) for the Kittel mode and WGM-like magnon  modes in  YIG microdisks under critical coupling.}
  \begin{ruledtabular}
  \begin{tabular}{cccc}
    $R$ 
      & $P_{\mathrm{Kittel}}$ 
      & $P_{\mathrm{mWGM}}$ 
      & $P_{\mathrm{Kittel}}/P_{\mathrm{mWGM}}$ \\($\mu$m)& (mW) &(mW)&\\
    \hline
    20 & 69.03 & 9.99 &  6.90\\
    30 & 134.69 & 18.07 & 7.45 \\
    40 & 246.41 & 23.40 & 10.53 \\
    50 & 361.85 & 32.06 & 11.28\\
  \end{tabular}
  \end{ruledtabular}
\end{table}
\section{Conclusion}
\label{sec:conclusion}

We have demonstrated numerically that employing WGM-like magnon modes in YIG disk resonators can substantially enhance the vacuum optomagnonic coupling rate and reduce the optical pump power required for microwave-to-optical conversion. This approach addresses two key challenges: weak optomagnonic coupling and the large mismatch between the TE--TM optical mode splitting and the magnon frequency. The coupling enhancement is primarily attributed to the reduced effective magnon mode volume resulting from the radial localization of WGM-like magnons, achieved by engineering an inhomogeneous static magnetic field. Furthermore, WGM-like magnon modes enable coupling between TE and TM optical modes with nonadjacent azimuthal indices, providing additional flexibility in selecting optical mode pairs that satisfy the triple-resonance condition. In addition, for disks with $R<50~\mu\mathrm{m}$, the optical quality factors of pedestal-supported resonators are higher than those of substrate-supported resonators~\cite{demirchyan2026magnon}. For the considered disk geometries, the optomagnonic coupling rate is enhanced by a factor of 2.6--3.4 compared with the Kittel mode. Under critical-coupling conditions, this enhancement reduces the incident optical pump power required to reach unit cooperativity by factors of 6.9--11.3, corresponding to pump powers of approximately $10-32~\mathrm{mW}$ and a maximum external conversion efficiency of 25\%. Finally, the proposed structure is experimentally feasible using the fabrication approach demonstrated in Ref.~\cite{yambe2026high}.

\begin{acknowledgments}
The work is financially supported by the Russian Science Foundation, project No. 25-22-00253. 
\end{acknowledgments}

\section*{Data Availability Statement}

The data that support the findings of this study are available from the corresponding authors upon reasonable request.

\appendix
\section{Optomagnonic Hamiltonian}
\label{App.A}
Magnon modes are described as small fluctuations $\delta\vec{M}(\vec{r},t)$ about the equilibrium magnetization $\vec{M}_0$, such that the total magnetization is $\vec{M}(\vec{r},t)=\vec{M}_0+\delta\vec{M}(\vec{r},t)$. The equilibrium magnetization $\vec{M}_0$ satisfies $ \vec{M}_0^2=M_s^2$ and is assumed to be aligned along the z-axis, while the magnetization fluctuations are transverse to it $\vec{M}_0\cdot\delta\vec{M}=0$. The dielectric permittivity tensor can then be written as:

\begin{equation}
    \label{eq.A1}
     \overleftrightarrow{\varepsilon}(\vec{M})=\varepsilon_0\left(\varepsilon_r\overleftrightarrow{I}+\delta\overleftrightarrow{\varepsilon}^{(0)}+\delta\overleftrightarrow{\varepsilon}^{(m)}\right),
\end{equation}
where $\delta\varepsilon^{(0)}_{ij}=-if\sum_{k}\varepsilon_{ijk}M_{0,k}$ and $\delta\varepsilon^{(m)}_{ij}=-if\sum_{k}\varepsilon_{ijk}\delta M_k$.

The second term in ~\eqref{eq.A1} can shift the eigenfrequencies of optical modes and mix their polarizations, whereas the third term gives rise to inelastic light scattering accompanied by the creation or annihilation of magnons.

We begin with the expression for the instantaneous electromagnetic energy in terms of real-valued fields \cite{jackson1962classical}:
\begin{equation}
    \label{eq.A2}
    U_{em}(t)=\frac{1}{2}\int\left[\vec{E}(\vec{r},t)\vec{D}(\vec{r},t)+\vec{B}(\vec{r},t)\vec{H}(\vec{r},t)\right]dV.
\end{equation}

As discussed above, at optical frequencies, the direct magnetic-dipole interaction between light and the spin system can generally be neglected. Therefore, to derive the optomagnonic interaction, it is sufficient to retain only the electric contribution to the electromagnetic energy, in which the magnetization dependence enters through the electric displacement field $\vec{D}(\vec{r},t)=\overleftrightarrow{\varepsilon}(\vec{M})\vec{E}(\vec{r},t)$.

The real-valued electric and displacement fields can be represented in terms of complex-valued amplitudes: $\vec{E}=\frac{\vec{\mathcal{E}}+\vec{\mathcal{E}}^{*}}{2}$, $\vec{D}=\frac{\vec{\mathcal{D}}+\vec{\mathcal{D}}^{*}}{2}$.
Averaging over a time interval $\tau$ satisfying $\omega_o^{-1}\ll\tau\ll\omega_m^{-1}$, we obtain:
\begin{equation}
    \label{eq.A3}
    \overline{U}_{el}(t)=\frac{1}{8}\int\left[\vec{\mathcal{E}}(\vec{r},t)\vec{\mathcal{D}}^{*}(\vec{r},t)+\vec{\mathcal{E}}^{*}(\vec{r},t)\vec{\mathcal{D}}(\vec{r},t)\right]dV.
\end{equation}

Using the constitutive relation between the electric displacement field and the electric field, together with Eq.~\eqref{eq.A1}, we obtain the magnetization-dependent contribution to the electromagnetic energy from Eq.~\eqref{eq.A3}:
\begin{equation}
    \label{eq.A4}
    \overline{U}=-\frac{i\varepsilon_0f}{4}\int_{V_{mag}}\vec{M}(\vec{r},t)\cdot\left[\vec{\mathcal{E}}^{*}(\vec{r},t)\times\vec{\mathcal{E}}(\vec{r},t)\right]dV.
\end{equation}
Recalling that $\vec{M}=\vec{M}_0+\delta\vec{M}$, we can separate Eq.~\eqref{eq.A4} into two contributions. The first contribution,
\begin{equation}
    \label{eq.A5}
    \overline{U}_F=-\frac{i\varepsilon_0f}{4}\int_{V_{mag}}\vec{M}_0\cdot\left[\vec{\mathcal{E}}^{*}(\vec{r},t)\times\vec{\mathcal{E}}(\vec{r},t)\right]dV,
\end{equation}
accounts for the static magneto-optical response associated with the equilibrium magnetization, including Faraday rotation. The second contribution,
\begin{equation}
    \label{eq.A6}
    \overline{U}_{OM}=-\frac{i\varepsilon_0f}{4}\int_{V_{mag}}\delta\vec{M}(\vec{r},t)\cdot\left[\vec{\mathcal{E}}^{*}(\vec{r},t)\times\vec{\mathcal{E}}(\vec{r},t)\right]dV,
\end{equation}
gives rise to inelastic photon–magnon scattering, known as Brillouin light scattering (BLS). Quantization of Eq.~\eqref{eq.A6} yields the optomagnonic interaction Hamiltonian. The quantized electric field can be expressed as:
\begin{equation}
\label{eq.A7}
\begin{aligned}
\hat{\vec{E}}(\vec{r},t)&=\hat{\vec{E}}^{(+)}(\vec{r},t)+\hat{\vec{E}}^{(-)}(\vec{r},t)\\
&=i\sum_{\alpha}\mathcal{E}_{\alpha}\left(\hat{a}_{\alpha}\vec{u}_{\alpha}(\vec{r})e^{-i\omega_{\alpha}t}-\hat{a}^{\dagger}_{\alpha}\vec{u}^{*}_{\alpha}(\vec{r})e^{i\omega_{\alpha}t}\right).
\end{aligned}
\end{equation}
With the optical mode profiles normalized such that $\text{max}|\vec{u}_{\alpha}(\vec{r})|=1$, in a dielectric resonator with relative permittivity $\varepsilon_r$, the single-photon electric-field amplitude is given by $\mathcal{E}_{\alpha}=\sqrt{\frac{\hbar\omega_{\alpha}}{2\varepsilon_0\varepsilon_rV_{o,\alpha}}}$, where $V_{o,\alpha}=\int_V |\vec{u}_{\alpha}(\vec{r})|^2dV$ denotes the effective mode volume. The Hamiltonian of the free electromagnetic field takes the form $\hat{H}_{ph}=\sum_{\alpha}\hbar\omega_{\alpha}\left(\hat{a}^{\dagger}_{\alpha}\hat{a}_{\alpha}+1/2\right)$. For small magnetization fluctuations $|\delta\vec{M}|\ll M_s$, the quantized magnetization field can be written as:
\begin{equation}
\label{eq.A8}
    \delta\hat{\vec{M}}(\vec{r},t)=M_s\sum_{\nu}\left(\delta \vec{m}_{\nu}(\vec{r})\hat{b}_{\nu} e^{-i\omega_{\nu} t}+\delta \vec{m}^{*}_{\nu}(\vec{r})\hat{b}^{\dagger}_{\nu} e^{+i\omega_{\nu} t}\right),
\end{equation}
with the corresponding free magnon Hamiltonian given by $\hat{H}_{m}=\sum_{\nu}\hbar\omega_{\nu}\left(\hat{b}^{\dagger}_{\nu}\hat{b}_{\nu}+1/2\right)$. The magnon mode profiles satisfy the following normalization condition:
\begin{equation}
\label{eq.A9}
    iM_s\int\vec{m}_0[\delta \vec{m}_{\nu}(\vec{r})\times \delta \vec{m}_{\nu}^{*}(\vec{r})] dV=g\mu_B,
\end{equation}
where $\vec{m}_0=\vec{M}_0/M_s$.
Identifying the complex field amplitudes with the corresponding quantized field operators $\mathcal{E}(\vec{r},t)\rightarrow2 \hat{\vec{E}}^{(+)}(\vec{r},t)$ and $\mathcal{E}^{*}(\vec{r},t)\rightarrow2 \hat{\vec{E}}^{(-)}(\vec{r},t)$, we obtain the photon–magnon interaction Hamiltonian from Eq.~\eqref{eq.A6}:
\begin{equation}
    \label{eq.A10}
    \hat{H}_{BLS}=-i\varepsilon_0f\int \delta\hat{\vec{M}}(\vec{r},t)\cdot\left[\hat{\vec{E}}^{(-)}(\vec{r},t)\times\hat{\vec{E}}^{(+)}(\vec{r},t)\right]dV.
\end{equation}
\section{Optical Whispering-Gallery Modes}
\label{App.B}
For a homogeneous, non-dispersive medium with $\mu_r \simeq 1$, Maxwell's equations yield the following wave equation:
\begin{equation}
\label{eq.B1}
\vec{\nabla}\times\vec{\nabla}\times\vec{E}-k_0^2\frac{\overleftrightarrow{\varepsilon}}{\varepsilon_0}\vec{E}=0,
\end{equation}
where $k_0=\omega/c$.

For inhomogeneous structures with spatially varying dielectric properties, the eigenvalue problem takes the more general form:
\begin{equation}
\label{eq.B2}
\vec{\nabla}\times\vec{\nabla}\times\vec {E}_\alpha(\vec{r})=\frac{\omega_\alpha^2}{c^2}\varepsilon_r( \vec{r})\vec{E}_\alpha(\vec{r}).
\end{equation}
For an ideal axisymmetric disk or ring resonator, the material parameters are independent of the azimuthal coordinate. Each optical eigenmode is therefore characterized by a well-defined azimuthal index $m_\alpha$. We label the optical modes by a composite index $\alpha=(m_\alpha,l_\alpha,p_\alpha,
\mathrm{pol}_\alpha)$, where $l_\alpha$ and $p_\alpha$ denote the radial and polar mode indices, respectively, and $\mathrm{pol}_\alpha$ specifies the predominant polarization. The electric field of mode $\alpha$ can then be expressed as:
\begin{equation}
\label{eq.B3}
\begin{aligned}
\vec{E}_{\alpha}(\rho,\phi,z)={}&e^{-im_{\alpha}\phi}\bigl[E_{\rho,\alpha}(\rho,z)\vec{e}_{\rho}+E_{\phi,\alpha}(\rho,z)\vec{e}_{\phi}\\
&\qquad+E_{z,\alpha}(\rho,z)\vec{e}_z\bigr].
\end{aligned}
\end{equation}

Analytical solutions in a homogeneous region take the form \cite{gorodetsky2011optical}:
\begin{subequations}
\label{eq.B4}
\begin{align}
\vec{E}_{\mathrm{TE}}&=C_{\mathrm{TE}}e^{-im\phi+i\beta z}\left[-\frac{im}{\rho}Z_m\vec{e}_{\rho}-\frac{\partial Z_m}{\partial\rho}\vec{e}_{\phi}\right],
\label{eq.B4.1}\\
\vec{E}_{\mathrm{TM}}&=-\frac{C_{\mathrm{TM}}}{\varepsilon_r\mu_r k_0}e^{-im\phi+i\beta z}
\biggl[
\begin{aligned}
&i\beta\frac{\partial Z_m}{\partial\rho}\vec{e}_\rho+\frac{m\beta}{\rho}Z_m\vec{e}_\phi\\
&\qquad +k_{\rho}^2Z_m\vec{e}_z
\end{aligned}
\biggr].
\label{eq.B4.2}
\end{align}
\end{subequations}

Here, $m$ denotes the azimuthal index of the optical mode. For optical modes with weak axial dependence,$|\beta|\ll k_\rho$. In this limit, $\vec{E}_{\mathrm{TM}}=-\frac{C_{\mathrm{TM}}}{\varepsilon_r\mu_r k_0}k_{\rho}^2Z_m e^{-im\phi}\vec{e}_z$.

For a disk of finite thickness, the distinction between TE and TM modes is generally approximate. It is therefore more appropriate to refer to quasi-TE and quasi-TM modes. To determine the optical WGMs numerically, we specify the geometrical dimensions of the resonator and the dielectric permittivities of the magnetic material, the substrate, and the surrounding medium. The eigenvalue problem given by Eq.~\eqref{eq.B2} is solved using the finite element method (FEM). For each eigenmode, we obtain its eigenfrequency and the corresponding unnormalized vector electric-field profile $\widetilde{\vec{E}}_\alpha(\vec{r})$. When radiation or material losses are taken into account, the eigenfrequencies of the open resonator become complex and can be written as $\widetilde{\omega}_\alpha=\omega_\alpha-i\kappa_\alpha/2$, where $\omega_\alpha$ is the resonance frequency and $\kappa_\alpha$ is the energy decay rate. The corresponding optical quality factor is $Q_\alpha=\omega_\alpha/\kappa_\alpha$.

To normalize the electric-field mode profile, we first determine its maximum amplitude:
\begin{equation}
\label{eq.B5}
E_{\alpha,\max}=\max_{\vec{r} \in V_\alpha}\sqrt{\widetilde{\vec{E}}_\alpha^*(\vec{r})\cdot\widetilde{\vec{E}}_\alpha(\vec{r})}.
\end{equation}
We then introduce the dimensionless mode profile $\vec{ u}_\alpha(\vec{r})=\frac{\widetilde{\vec{E}}_\alpha(\vec{r})}{E_{\alpha,\max}}$, which satisfies $\max|\vec{u}_\alpha(\vec{r})|=1$. As in the quantization of the electric field discussed above, the normalized spatial profile can then be used to determine the effective mode volume $V_{o,\alpha}$ and the single-photon electric-field amplitude $\mathcal{E}_\alpha$. Thus, each optical mode is fully characterized by its resonance frequency $\omega_\alpha$, normalized spatial profile $\vec{u}_\alpha(\vec{r})$, effective mode volume $V_{o,\alpha}$, and quality factor $Q_\alpha$. The above treatment is valid for non-dispersive media and sufficiently high-Q optical modes.
\section{Numerical Calculation and Normalization of WGM-like Magnon Modes}
\label{App.C}
Neglecting damping, the magnetization dynamics are governed by the Landau--Lifshitz equation:
\begin{equation}
\label{eq.C1}
\frac{\partial\vec {M}}{\partial t}=-\gamma\mu_0\,\vec {M}\times\vec {H}_{\mathrm{eff}},
\end{equation}
where $\gamma>0$ is the magnitude of the gyromagnetic ratio, and the effective magnetic field includes contributions from the external magnetic field, exchange interaction, magnetic anisotropy, and other relevant interactions. The equilibrium magnetization configuration must first be determined. In the present case, we assume that $\vec {M}_0=M_s\vec{e}_z$. Writing the total magnetization as $\vec {M}=\vec {M}_0+\delta\vec {M}$, the Landau-Lifshitz equation can be linearized around the equilibrium configuration. Solving the resulting eigenvalue problem yields the eigenfrequencies and complex spatial profiles of transverse magnetization oscillations. Each eigenmode with a positive frequency $\omega_\nu$ is characterized by a complex spatial profile: 
\begin{equation}
\label{eq.C2}
\delta\widetilde{\vec{m}}_\nu(\vec{r})=\delta\widetilde {m}_{x,\nu}(\vec{r})\vec{e}_x+\delta\widetilde{m}_{y,\nu}(\vec{r})\vec{e}_y.
\end{equation}
Here and throughout this work, the tilde denotes an unnormalized complex magnetization mode profile. Unlike the spatially uniform Kittel mode, WGM-like magnon modes exhibit nonuniform spatial distributions and a well-defined azimuthal dependence. The magnon modes are calculated numerically using mumax+. The simulation parameters are chosen to ensure that the equilibrium magnetization is aligned along the $z$-axis. The system is then excited by a weak external magnetic-field pulse. During the simulation, the spatiotemporal distributions of the transverse magnetization components are recorded: $\delta m_x^{\mathrm{num}}(\vec {r},t), \delta m_y^{\mathrm{num}}(\vec {r},t)$.

To extract the complex spatial profile of a mode with frequency $\omega_\nu$, we perform a temporal Fourier transform:
\begin{equation}
\label{eq.C3}
\delta\widetilde m_{j,\nu}(\vec {r})=\frac{1}{T}\int_0^T\delta m_j^{\mathrm{num}}(\vec{r},t)e^{i\omega_\nu t}\,dt,\qquad j=x,y.
\end{equation}
This procedure yields the complex components of the magnon mode profile, whose amplitudes depend on the excitation parameters. However, this dependence is irrelevant for the subsequent calculations, since the profile will be normalized to a single magnon excitation. To analyze the polarization of the magnon mode, we decompose the resulting profile into circular polarization components using the basis $\vec{e}_\pm=\frac{\vec{e}_x\pm i\vec{e}_y}{\sqrt{2}}$:
\begin{equation}
\label{eq.C4}
\delta\widetilde{\vec {m}}_\nu(\vec{r})=\delta\widetilde m_{+,\nu}(\vec{r})\vec {e}_{+}+\delta\widetilde m_{-,\nu}(\vec{r})\vec{e}_{-},
\end{equation}
where $\delta\widetilde m_{+,\nu}(\vec{r})=\frac{\delta\widetilde m_{x,\nu}(\vec{r})-i\delta\widetilde m_{y,\nu}(\vec{r})}{\sqrt{2}}$,\quad $\delta\widetilde m_{-,\nu}(\vec{r})=\frac{\delta\widetilde m_{x,\nu}(\vec{r})+i\delta\widetilde m_{y,\nu}(\vec{r})}{\sqrt{2}}$. For perfectly circularly polarized positive-frequency precession $\delta\widetilde m_{-,\nu}(\vec{r})=0$. However, in a realistic disk, magnon modes may exhibit elliptical polarization. To assess the validity of the circular polarization approximation, we introduce the following parameter:
\begin{equation}
\label{eq.C5}
\eta_{\nu}=\frac{\int_{V_{\mathrm{mag}}}|\delta\widetilde m_{-,\nu}(\vec{r})|^2\,dV}{\int_{V_{\mathrm{mag}}}|\delta\widetilde m_{+,\nu}(\vec{r})|^2\,dV}.
\end{equation}
If $\eta_{\nu}\ll1$, the positive-frequency mode profile is predominantly polarized along $\vec{e}_{+}$, and the circular polarization approximation can be used. We now consider a WGM-like magnon mode labeled by a composite index $\nu$, which includes its azimuthal index $m_\nu$ and the remaining mode indices. For definiteness, we consider modes with the azimuthal dependence corresponding to $\sigma_{\nu}=-1$ in the notation of the main text. Within the circular polarization approximation, its complex spatial profile can be expressed as:
\begin{equation}
\label{eq.C6}
\delta\widetilde{\vec {m}}_{\nu}(\rho,\phi,z)=F_{\nu}(\rho,z)e^{-im_{\nu}\phi}\vec e_+,
\end{equation}
where $F_{\nu}(\rho,z)$ describes the radial and axial dependence of the mode, while the phase factor $e^{-im_{\nu}\phi}$ specifies its azimuthal dependence in the fixed Cartesian circular polarization basis. To determine $F_{\nu}(\rho,z)$ from the mumax+ simulation results, we first calculate the circular component $\delta\widetilde m_{+,\nu}(\rho,\phi,z)$ and then extract the corresponding azimuthal Fourier harmonic:
\begin{equation}
\label{eq.C7}
F_{\nu}(\rho,z)=\frac{1}{2\pi}\int_0^{2\pi}\delta\widetilde m_{+,\nu}(\rho,\phi,z)e^{im_{\nu}\phi}\,d\phi.
\end{equation}
The resulting profile $F_{\nu}(\rho,z)$ has an arbitrary amplitude determined by the parameters of the numerical excitation. We therefore introduce a dimensionless spatial profile defined by $\Theta_{\nu}(\rho,z)=\frac{F_{\nu}(\rho,z)}{\max|F_{\nu}(\rho,z)|}$ such that $\max|\Theta_{\nu}|=1$. The desired mode profile normalized to a single magnon excitation can then be written as:
\begin{equation}
\label{eq.C8}
\delta\vec {m}_{\nu}(\rho,\phi,z)=\mathcal{N}_{\nu}\Theta_{\nu}(\rho,z)e^{-im_{\nu}\phi}\vec{e}_{+},
\end{equation}
where $\mathcal{N}_{\nu}$ is the as-yet undetermined normalization amplitude. We choose its phase such that $\mathcal{N}_{\nu}>0$. We now apply the normalization condition given by Eq.~\eqref{eq.A9}. Taking into account that $\vec {e}_+\times\vec{e}_+^*=-i\vec {e}_z$, substitution of Eq.~\eqref{eq.C8} into Eq.~\eqref{eq.A9} gives:
\begin{equation}
\label{eq.C9}
M_s \mathcal{N}_{\nu}^{2}\int_{V_{\mathrm{mag}}}|\Theta_{\nu}(\rho,z)|^2\,dV=g\mu_B.
\end{equation}
We define the effective magnon mode volume associated with mode $\nu$ as $V_{m,\nu}=\int_{V_{\mathrm{mag}}}|\Theta_{\nu}(\rho,z)|^2\,dV$. This quantity can be evaluated directly from the unnormalized mode profile obtained from the mumax+ simulations:
\begin{equation}
\label{eq.C10}
V_{m,\nu}=\frac{\int_{V_{\mathrm{mag}}}|F_{\nu}(\rho,z)|^2\,dV}{\max|F_{\nu}(\rho,z)|^2}.
\end{equation}
Consequently, $\mathcal{N}_{\nu}=\sqrt{\frac{g\mu_B}{M_sV_{m,\nu}}}$, and the WGM-like magnon mode normalized to a single magnon excitation takes the form:
\begin{equation}
\label{eq.C11}
\delta\vec {m}_{\nu}(\rho,\phi,z)
=\sqrt{\frac{g\mu_B}{M_sV_{m,\nu}}}
\Theta_{\nu}(\rho,z)
e^{-im_{\nu}\phi}\vec {e}_+.
\end{equation}

\section{Optical Quality Factor and Decay Rate}
\label{App.D}

\begin{figure*}[t]
\centering
\includegraphics[width=\textwidth]{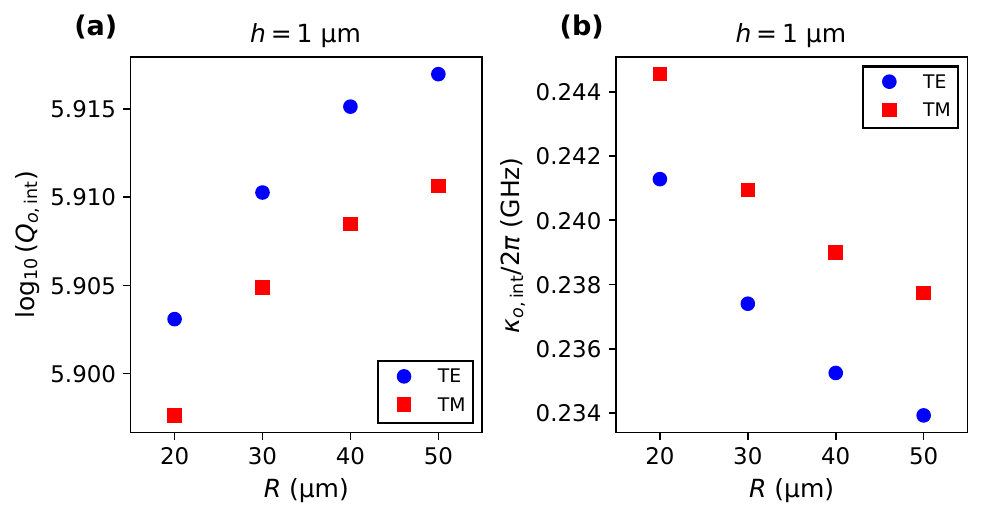}
\caption{\label{fig:Q}(a) Logarithm of the intrinsic optical quality factor $\log_{10}Q_{o,\mathrm{int}}$ and (b) intrinsic optical energy decay rate $\kappa_{o,\mathrm{int}}/2\pi$ as functions of the YIG disk radius for quasi-TE and quasi-TM optical WGMs near $\lambda=1.55~\mu\mathrm{m}$.}
\end{figure*}

Figure~\ref{fig:Q} shows the logarithm of the intrinsic optical quality factor (a) and the intrinsic optical energy decay rate (b) as functions of the YIG disk radius.

\bibliography{apssamp}

\end{document}